\documentclass[journal]{IEEEtran}
\usepackage[utf8]{inputenc}
\usepackage[T1]{fontenc}
\usepackage{amsmath,amssymb}
\usepackage{bm}
\usepackage{graphicx}
\usepackage{array}
\usepackage{xcolor}
\usepackage{url}
\usepackage[nocompress]{cite}
\usepackage[ruled,vlined,linesnumbered]{algorithm2e}

\newcommand{\E}{\mathbb{E}}
\newtheorem{proposition}{Proposition}
\newcommand{\cN}{\mathcal{N}}
\newcommand{\cJ}{\mathcal{J}}
\newcommand{\cS}{\mathcal{S}}
\newcommand{\cA}{\mathcal{A}}
\newcommand{\cP}{\mathcal{P}}
\newcommand{\cT}{\mathcal{T}}
\newcommand{\cV}{\mathcal{V}}
\newcommand{\bx}{\mathbf{x}}
\newcommand{\bp}{\mathbf{p}}
\newcommand{\bt}{\mathbf{t}}
\newcommand{\bb}{\mathbf{b}}
\newcommand{\ind}{\mathbb{I}}
\newcommand{\Tpf}{T^{\mathrm{pf}}}
\newcommand{\Tep}{T_{\mathrm{ep}}}
\newcommand{\rld}{r^{\mathrm{ld}}}
\newcommand{\rbh}{r^{\mathrm{bh}}}
\newcommand{\dbh}{\delta^{\mathrm{bh}}}
\newcommand{\tho}{t^{\mathrm{ho}}}
\newcommand{\Tmg}{T^{\mathrm{mg}}}

\newcommand{\fgVehOne}{163.3}
\newcommand{\fgVehTwo}{191.6}
\newcommand{\hoTwoFast}{45.9}
\newcommand{\mcBgvNB}{25.0}
\newcommand{\mcBgvPen}{10.2}
\newcommand{\mcBgvVCG}{24.0}

\newcommand{\mcBudOracleShareMax}{91.8}
\newcommand{\mcBudOracleShareMin}{87.5}
\newcommand{\mcBudPenBgvQuarter}{48.0}
\newcommand{\mcBudRevGainMax}{42.7}
\newcommand{\mcBudRevGainMin}{18.5}
\newcommand{\mcGainAdd}{31.5}
\newcommand{\mcGainAddGthree}{25.4}
\newcommand{\mcGainSA}{64.5}
\newcommand{\mcGainVCGc}{57.4}
\newcommand{\mcGammaAdd}{10}
\newcommand{\mcGammaHA}{3}
\newcommand{\mcGammaList}{3, 10, 30}
\newcommand{\mcHA}{4.58}
\newcommand{\mcLspMultiAddFifteen}{14.3}
\newcommand{\mcLspMultiAddTen}{69.1}
\newcommand{\mcLspMultiAddTwenty}{15.7}
\newcommand{\mcLspMultiHAFifteen}{26.4}
\newcommand{\mcLspMultiHATen}{41.0}
\newcommand{\mcLspMultiHATwenty}{27.1}
\newcommand{\mcLspPayAddFifteen}{0.65}
\newcommand{\mcLspPayAddTwenty}{0.61}
\newcommand{\mcLspPayHAFifteen}{1.14}
\newcommand{\mcLspPayHATwenty}{1.20}
\newcommand{\mcNSeeds}{5}
\newcommand{\mcOracleShare}{87.5}
\newcommand{\mcPairDiff}{1.10}
\newcommand{\mcPairHi}{1.15}
\newcommand{\mcPairLo}{1.04}
\newcommand{\mcPen}{4.67}
\newcommand{\mcRbhRevGainAtOne}{31.5}
\newcommand{\mcRbhRevGainAtQuarter}{6.0}
\newcommand{\mcRbhRevGainAtTen}{0.8}
\newcommand{\mcRbhRevGainAtTwo}{42.0}
\newcommand{\mcRgtFreeHA}{2.34}
\newcommand{\mcRgtFreeShareHA}{51}
\newcommand{\mcRgtSA}{1.49}
\newcommand{\mcRgtShareHA}{5.8}
\newcommand{\mcRgtVCGc}{4.19}
\newcommand{\mcSpdAddRevThirty}{1.27}
\newcommand{\mcSpdAddRgtThirty}{1.20}
\newcommand{\mcSpdRevGainAtFifteen}{32.1}
\newcommand{\mcSpdRevGainAtFive}{-3.7}
\newcommand{\mcSpdRevGainAtTen}{10.2}
\newcommand{\mcSpdRevGainAtThirty}{64.2}
\newcommand{\mcSpdRevGainAtTwenty}{52.8}
\newcommand{\mcSpdRevGainAtZero}{6.0}
\newcommand{\mcSpdRgtShareMax}{13.4}
\newcommand{\mcThinkAdd}{0.58}
\newcommand{\mcThinkAddRgt}{1.21}
\newcommand{\mcThinkHA}{1.76}
\newcommand{\mcThinkRgtShare}{4.2}
\newcommand{\mcWelfareAdd}{5.06}
\newcommand{\mcWelfareHA}{5.13}
\newcommand{\msAllDropHA}{10.7}
\newcommand{\msAllGainAdd}{14.8}
\newcommand{\msAttRangeFour}{0.40 to 0.43}
\newcommand{\msAttRangeZero}{0.20 to 0.22}
\newcommand{\msContRev}{2.35}
\newcommand{\msContRgt}{0.80}
\newcommand{\msIbrDropHA}{13.0}
\newcommand{\msNoBundleProb}{74.2}
\newcommand{\msRgtShHA}{0.43}
\newcommand{\msRgtStHA}{0.30}
\newcommand{\msRgtTrPnnNineHA}{0.65}
\newcommand{\ptKeepAll}{92.7}
\newcommand{\ptLossMax}{10.8}
\newcommand{\ptLossMin}{3.0}
\newcommand{\rldMin}{0.57}
\newcommand{\scAFiveSix}{16807}
\newcommand{\scIterDef}{0.44}
\newcommand{\scIterFiveSix}{13.87}
\newcommand{\scLatDef}{0.41}
\newcommand{\scLatFiveSix}{2.79}

\begin{document}
\bstctlcite{BSTcontrol}
\title{Learning Bundle Auctions for KV-Cache Trading Across Handovers in Vehicular Edge LLM Services}

\author{Thuan Van Le
\thanks{T. V. Le is with the Faculty of Electrical and Electronic Engineering, Phenikaa School of Engineering, Phenikaa University, Hanoi 12116, Vietnam (e-mail: thuan.levan@phenikaa-uni.edu.vn).}
}

\maketitle

\begin{abstract}
In vehicular edge large language model (LLM) services, retaining the key-value (KV) cache across conversation turns reduces the time to first token (TTFT). An edge computing provider must allocate and price scarce KV memory among competing LLM service providers (LSPs), whose valuations depend on private session data and vehicle mobility. We derive TTFT-based valuations that account for multiple handovers between consecutive turns and establish their monotonicity and superadditivity under separable session values. We then propose a handover-aware KV auction (HA-KVA) that learns allocation and payment rules from bundle bids. Its lottery allocation guarantees integral supply feasibility, and its budget-capped payments guarantee budget feasibility and individual rationality in expectation over the lottery for truthful bidders. An augmented-Lagrangian objective reduces the empirical regret without guaranteeing dominant-strategy truthfulness. In a three-server vehicular edge market, HA-KVA earns \mcGainAdd\,\% more revenue at truthful bids than its single-server-bid counterpart and \mcGainVCGc\,\% more than budget-clipped Vickrey--Clarke--Groves. Under simultaneous approximate best-response deviations, its revenue remains \msAllGainAdd\,\% higher than that of the single-server-bid counterpart. In the tested settings, the benefit of bundle pricing is largest at high vehicle speeds and intermediate backhaul rates.
\end{abstract}


\section{Introduction}\label{sec:intro}
\subsection{Research Context}
\IEEEPARstart{L}{arge} language model (LLM) assistants are moving into the connected vehicles of the Internet of Vehicles (IoV), where drivers and passengers hold conversations with many turns. Onboard hardware can hold only small models, so the requests are offloaded to edge servers (ESs) at roadside units (RSUs) along the road~\cite{11091354,11291168}. At every turn, the engine receives the whole conversation as the prompt prefix, so the time to first token (TTFT) of a long conversation is dominated by the prefill of tokens processed in earlier turns~\cite{298501}. Keeping the key-value (KV) cache of those tokens avoids this repeated computation~\cite{kwon2023vllm,3737916,298501}, so KV reuse trades the memory of the server for the time of its graphics processing units (GPUs)~\cite{3773772}.

\begin{table*}[t]
\centering
\caption{Comparison between the proposed work and representative related studies.}
\label{tab:novelty_comparison}
\renewcommand{\arraystretch}{0.98}
\setlength{\tabcolsep}{2.4pt}
\scriptsize
\resizebox{\linewidth}{!}{
\begin{tabular}{|p{2.15cm}|>{\centering\arraybackslash}p{1.75cm}|c|c|c|c|c|c|p{6.4cm}|}
\hline
\textbf{Work} &
\textbf{System / Method} &
\shortstack{\textbf{KV}\\ \textbf{reuse}} &
\shortstack{\textbf{Vehicle}\\ \textbf{handover}} &
\shortstack{\textbf{Incentive /}\\ \textbf{auction}} &
\shortstack{\textbf{Revenue}\\ \textbf{objective}} &
\shortstack{\textbf{Buyer}\\ \textbf{budgets}} &
\shortstack{\textbf{Learned}\\ \textbf{mechanism}} &
\textbf{Main Focus / Difference} \\
\hline \hline

\cite{11091354,11291168}
& Vehicular edge LLM inference
& \checkmark & & & & & &
Run or accelerate LLM inference at RSUs for vehicle users, without pricing the edge memory. \\
\hline

\cite{kwon2023vllm,3737916,298501,3773772,3651890,3768039,zhang2026edgeflow,zhang2026buykv}
& KV-cache serving systems
& \checkmark & & & & & &
Reuse, store, compress, migrate, or sell KV caches of one operator or of public documents, without pricing the KV memory of mobile sessions. \\
\hline

\cite{11738728,kim2026impactho,ding2026pallas}
& Edge LLM handover
& \checkmark & \checkmark & & & & &
Schedule KV transfer and prefill around the handover to minimize interruption or worst-user delay, without competing providers or payments. \\
\hline

\cite{liu2026iemas,harris2026inference}
& Cache-aware LLM auctions
& \checkmark & & \checkmark & & & &
Route or prioritize requests with VCG-type rules that keep KV locality and maximize welfare, in data centers or agent networks without mobility. \\
\hline

\cite{11417298,11352984}
& Edge LLM model caching
& & & \checkmark & & & &
Cache LLM models at edge or space-air-ground servers and allocate them by double Dutch or DQN-driven auctions, without per-session KV values. \\
\hline

\cite{10938918,11313628,11395299}
& Edge AI and vehicular auctions
& & & \checkmark & \checkmark & & &
Price edge AI inference or vehicular computing resources with repeated or truthful auctions and dynamic pricing, without KV reuse or bundle values. \\
\hline

\cite{3470442,3600270,curry2022ama,3666122,8422743}
& DL-based optimal auctions
& & & \checkmark & \checkmark & & \checkmark &
Learn revenue-maximizing auctions under regret or exact IC constraints for generic items or edge computing units, without budgets. \\
\hline

\cite{3237383,10255300}
& DL-based auctions with budgets
& & & \checkmark & \checkmark & \checkmark & \checkmark &
Learn revenue-maximizing auctions under regret-based IC, IR, and budget constraints for generic items or edge computing units with additive valuations. \\
\hline \hline

\textbf{Ours}
& Handover-aware KV auction
& \checkmark & \checkmark & \checkmark & \checkmark & \checkmark & \checkmark &
Price mobility-induced KV bundle values using a learned lottery auction with supply and budget guarantees, expected IR, and empirical regret minimization. \\
\hline
\end{tabular}}
\end{table*}
Vehicles make KV reuse harder in two ways. First, the memory of a roadside ES is small, and the KV cache of a long conversation takes a large part of it. When several LLM service providers (LSPs), such as the assistant services of carmakers and navigation apps, rent the ESs of one edge computing provider (ECP), they compete for the KV memory of the same servers. Second, a vehicle often hands over to another cell between two turns, which separates the session from its KV cache. The cache then has to be moved over the backhaul or rebuilt by prefill at the new server~\cite{11738728,kim2026impactho,ding2026pallas}, and a fast vehicle with a long think time may cross several cells before its next prompt.

The ECP therefore has to decide which LSP keeps KV memory at which ES and at what price. The value of this memory to an LSP depends on information that the LSP holds: the context lengths of its sessions, the time its users take to write the next prompt, the routes and speeds of its vehicles, and how much a shorter TTFT is worth to its business. A selfish LSP may misreport this value to pay less, so an auction is a natural mechanism for this market. To be useful to the ECP, the auction should maximize the revenue of the ECP. It should also make truthful bidding the best strategy of every LSP, that is, incentive compatibility (IC), give every LSP a nonnegative utility, that is, individual rationality (IR), and keep every payment within the budget (BG) of the LSP.

A simple picture shows why vehicular mobility changes the auction. Consider a driver who asks a follow-up question about half a minute after the last answer. If the vehicle stays in its cell, the KV cache kept at the serving ES cuts the TTFT of the next turn. If the vehicle hands over first, the cache helps only if it reaches the new ES in time. Room for the cache at the ES that the vehicle enters lets the old ES push the cache there right after the handover, while the driver is still speaking the next prompt. For such users, a KV unit at the serving ES and a unit at a nearby ES can be worth more together than the sum of their separate values, that is, they can be complements. An auction that collects only single-ES bids cannot directly distinguish LSPs with identical singleton values but different migration complementarities. Bundle bids expose such differences, leading to a multi-item revenue maximization problem with budgets for which no general analytical solution is known.

\subsection{Related Work}
LLM inference has been brought to vehicular edge networks in~\cite{11091354,11291168}, and KV-cache reuse is a core technique of LLM serving systems. Paged KV memory was proposed in~\cite{kwon2023vllm}, prefix reuse through a radix tree in~\cite{3737916}, reuse across the turns of a conversation with layer-wise loading in~\cite{298501}, and a KV-cache-centric disaggregated architecture in~\cite{3773772}. KV caches were compressed and streamed over the network in~\cite{3651890}, the KV workload of a cloud provider was characterized in~\cite{3768039}, KV caches were migrated between collaborating edge servers in~\cite{zhang2026edgeflow}, and precomputed KV caches of public documents were sold in~\cite{zhang2026buykv}. These systems either run one operator or sell document caches, and none of them prices the KV memory of mobile sessions.

For the handover of edge LLM sessions, the prefill length and the backhaul schedule of KV transfers were jointly selected to minimize the worst-user handover delay in~\cite{11738728}, KV entries were ordered by importance for simultaneous handovers in~\cite{kim2026impactho}, and the KV cache was prepared at the predicted target before the handover in~\cite{ding2026pallas}. These works minimize latency for a single operator. They do not consider the value of KV memory to competing providers or how to sell it.

Incentive mechanisms for LLM serving and edge AI have appeared only recently. Requests were routed among LLM agents by a matching based on the Vickrey--Clarke--Groves (VCG) mechanism~\cite{vickrey1961,clarke1971multipart,groves1973incentives} in~\cite{liu2026iemas}, users bid for request priority under a prefix-tree schedule in~\cite{harris2026inference}, model caching for long-context serving was combined with a double Dutch auction in~\cite{11417298}, and LLM agents were provisioned in space-air-ground networks with a second-price auction driven by a deep Q-network in~\cite{11352984}. The first three of these mechanisms maximize the social welfare. Repeated truthful auctions for edge AI inference were designed in~\cite{10938918}, dynamic pricing for deep neural network inference at the edge in~\cite{11313628}, and a truthful offloading mechanism among vehicles in~\cite{11395299}. For revenue, the optimal auction of a single item is known in closed form~\cite{myerson1981optimal}, and multi-item auctions were learned as neural networks under a regret constraint in~\cite{3470442}, with private budgets in~\cite{3237383}, with attention in~\cite{3600270}, and as affine maximizers in~\cite{curry2022ama,3666122}. Deep learning (DL)-based optimal auctions were applied to edge computing in~\cite{8422743} and, with IC, IR, and BG constraints, to the Metaverse in~\cite{10255300}, both with additive values of generic computing units. These edge auctions sell generic computing units with additive valuations, without KV reuse or handover. None of the mechanisms above values KV memory by the TTFT that it saves or prices the coupling that handover creates between servers, as Table~\ref{tab:novelty_comparison} summarizes.

\subsection{Motivation and Contributions}
\begin{figure*}[t]
\centering
\includegraphics[width=\textwidth]{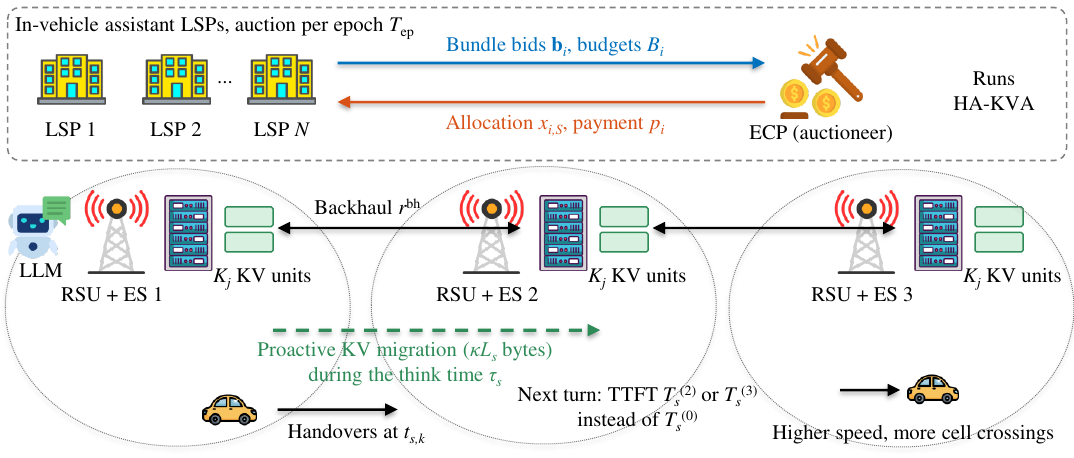}
\caption{System model. LSPs bid for KV units at roadside ESs, and the ECP runs HA-KVA once per epoch. Reserved destination memory enables proactive KV migration during the think time, including sessions that cross multiple cells before the next turn.}
\label{fig:system}
\end{figure*}
The works above leave a gap between the systems that reuse KV caches across handovers and the mechanisms that sell edge resources. The systems treat KV memory as free inside one operator, and the mechanisms either maximize welfare or assume additive values of generic resources. Motivated by this gap, this paper designs a revenue-maximizing auction in which an ECP sells KV units of its roadside ESs to LSPs that serve multi-turn sessions of in-vehicle assistants. The main contributions of this paper are as follows.
\begin{itemize}
\item We model an IoV market in which the ECP sells KV units at the roadside ESs of a road segment to budget-constrained LSPs, and we derive the value of a unit from the TTFT that KV reuse saves at the next turn, along the path of the vehicle through the cells of the road, including several handovers before one turn.
\item We establish that the mobility-aware bundle valuations are monotone and superadditive under separable session values. Strict complementarity can arise from migration opportunities between nearby ESs, whereas stationary vehicles yield additive valuations.
\item We design the handover-aware KV auction (HA-KVA), whose lottery allocation and capped payments guarantee integral supply feasibility, budget feasibility, and individual rationality in expectation over the lottery for truthful bidders. An augmented-Lagrangian objective reduces the empirical regret, and stronger held-out attacks assess the strategic robustness.
\item We evaluate HA-KVA against conventional and learned auctions, including an additive-bid counterpart and a non-residual bundle auction. HA-KVA improves the truthful-bid revenue over the additive-bid counterpart by \mcGainAdd\,\% and the revenue under simultaneous approximate best-response deviations by \msAllGainAdd\,\%, and its truthful-bid revenue gain reaches \mcSpdRevGainAtTwenty\,\% at 20~m/s.
\end{itemize}

\subsection{Organization and Notations}
The rest of the paper is organized as follows. Section~\ref{sec:model} presents the system model, Section~\ref{sec:problem} formulates the problem, Section~\ref{sec:algo} presents HA-KVA, Section~\ref{sec:results} reports the simulation results, and Section~\ref{sec:conclusion} concludes the paper. Scalars are written in italic, sets in calligraphic letters, and vectors in bold lower case. $\E[\cdot]$ denotes the expectation, $[z]^{+}=\max\{0,z\}$, $\ind\{\cdot\}$ is the indicator function, and $|\cS|$ is the number of elements of the set $\cS$.

\section{System Model}\label{sec:model}
This section first describes the network and the market, then models the TTFT of a turn with and without KV reuse, the handover of a user between two turns, and the value of KV units to an LSP. It ends with the auction model.

\subsection{Network and Market Model}

We consider a road segment covered by a sequence of cells, where an ECP operates a set $\cJ=\{1,\dots,J\}$ of ESs numbered along the road. Each ES is co-located with the RSU or base station of one cell, and consecutive ESs are connected by backhaul links. Every ES runs the same LLM on its GPUs and keeps KV caches in its GPU memory and host memory, as shown in Fig.~\ref{fig:system}. A set $\cN=\{1,\dots,N\}$ of LSPs serves its users through these ESs. A user of LSP $i\in\cN$, a driver or passenger of a vehicle, holds a multi-turn session with the LLM, and $\cS_{i}$ denotes the set of sessions of LSP $i$ that are active on the segment.

The ECP sells KV memory in units. One KV unit at ES $j$ reserves memory for $Q$ tokens of KV cache, together with the transfer capacity needed to load these tokens into the GPU, for one auction epoch of length $\Tep$ seconds. ES $j$ offers $K_{j}$ units per epoch, and an LSP buys at most one unit per ES. At the start of each epoch, the ECP runs an auction among the LSPs, and the units it sells are held until the end of the epoch. Without a unit, the KV cache of a session is evicted after its turn, and the next turn is served by a full prefill on the shared GPU capacity of the ES, which every LSP pays for through its flat service contract. The auction therefore sells only the benefit of KV reuse. LSP $i$ has a budget of $B_{i}$ for KV units per epoch, which the ECP knows, for example from a prepaid deposit, as in~\cite{10255300}.

\subsection{KV-Cache Reuse and TTFT Model}
The size of the KV cache grows linearly with the number of tokens. An LLM with $n_{\mathrm{L}}$ layers, $n_{\mathrm{KV}}$ KV heads per layer, head dimension $d_{\mathrm{h}}$, and $\zeta$ bytes per stored element keeps a key vector and a value vector per head and layer for each token. The KV size per token, in bytes, is therefore given by
\begin{equation}\label{eq:kappa}
\kappa = 2\,n_{\mathrm{L}}\,n_{\mathrm{KV}}\,d_{\mathrm{h}}\,\zeta.
\end{equation}

The prefill time follows from the number of floating-point operations (FLOPs) of a forward pass. In~\cite{kaplan2020scaling}, the forward pass of one token that attends to $n_{\mathrm{ctx}}$ tokens was shown to cost about $2N_{\mathrm{p}}+2n_{\mathrm{L}}n_{\mathrm{ctx}}d_{\mathrm{a}}$ FLOPs, where $N_{\mathrm{p}}$ denotes the number of non-embedding parameters and $d_{\mathrm{a}}$ the attention dimension. When $n$ new tokens are appended to $m$ tokens whose KV cache is available, the $k$th new token attends to $m+k$ tokens. Summing over the new tokens, the prefill FLOPs are given by
\begin{align}\label{eq:flops}
\Phi(n,m) &= \sum_{k=1}^{n}\big(2N_{\mathrm{p}}+2n_{\mathrm{L}}d_{\mathrm{a}}(m+k)\big) \nonumber\\
&= 2N_{\mathrm{p}}n + n_{\mathrm{L}}d_{\mathrm{a}}\,n\,(2m+n+1),
\end{align}
and the prefill time is expressed as
\begin{equation}\label{eq:tpf}
\Tpf(n,m) = \frac{\Phi(n,m)}{\eta C},
\end{equation}
where $C$ denotes the peak FLOP rate of the GPU of an ES in FLOP/s and $\eta\in(0,1]$ the fraction of that rate achieved during prefill.

We now write the TTFT of the next turn of a session $s\in\cS_{i}$ under the four cases that can occur. Let $c_{s}\in\cJ$ denote the serving ES of session $s$ at the start of the epoch, $L_{s}$ the number of tokens of its conversation so far, $\ell_{s}$ the number of tokens of its next prompt, and $\tau_{s}$ its think time in seconds. The think time is the time between the end of the last answer and the arrival of the next prompt. The uplink delay of the prompt and the network delay of the first token appear in every case and cancel in the TTFT saving, so they are omitted. Without a KV unit, the ES prefills the whole conversation, and the TTFT is given by
\begin{equation}\label{eq:t0}
T_{s}^{(0)} = \Tpf(L_{s}+\ell_{s},0).
\end{equation}
When the LSP holds a unit at $c_{s}$ and the vehicle is still in the cell at the next turn, the ES loads the stored KV cache from its host memory into the GPU and prefills only the new prompt. The engine can always ignore the cache and prefill the whole conversation, so the TTFT is expressed as
\begin{equation}\label{eq:t1}
T_{s}^{(1)} = \min\Big\{T_{s}^{(0)},\ \frac{\kappa L_{s}}{\rld} + \Tpf(\ell_{s},L_{s})\Big\},
\end{equation}
where $\rld$ denotes the rate in bytes/s at which the ES moves KV data from its host memory to the GPU. The loading term is an upper bound, because layer-wise loading can overlap it with the computation~\cite{298501}. By~\eqref{eq:flops}, loading the cache saves $2N_{\mathrm{p}}L_{s}+n_{\mathrm{L}}d_{\mathrm{a}}L_{s}(L_{s}+1)$ FLOPs, so the second term of~\eqref{eq:t1} is the smaller one whenever $\rld>\kappa\eta C/(2N_{\mathrm{p}})$, which is \rldMin~GB/s for the parameters of Section~\ref{sec:results}.

When the vehicle leaves the cell of $c_{s}$ before the next turn, the KV cache has to cross the backhaul. Assuming pipelined forwarding through intermediate ESs and a fixed effective bottleneck rate, the transfer time of a KV cache from ES $c_{s}$ to an ES $h$ hops away is modeled as
\begin{equation}\label{eq:tmg}
\Tmg_{s}(h) = h\,\dbh + \frac{\kappa L_{s}}{\rbh},
\end{equation}
where $\dbh$ denotes the per-hop backhaul latency in seconds and $\rbh$ the effective per-transfer bottleneck rate in bytes/s. Intermediate forwarding does not require a persistent KV reservation. The transferred cache arrives in the host memory of the new ES and is then loaded into its GPU, as in~\eqref{eq:t1}. If the LSP holds a unit at $c_{s}$ and room for session $s$ at the ES that the vehicle enters, the serving ES starts the transfer at the handover, as in the proactive design of~\cite{ding2026pallas}. Let $h_{s}$ denote the number of hops between $c_{s}$ and the ES of the next turn and $\tho_{s}\in[0,\tau_{s}]$ the instant of the last handover before the next turn, measured from the end of the last answer. The transfer overlaps with the remaining think time $\tau_{s}-\tho_{s}$. If it has not finished when the next prompt arrives, the new ES either waits for it or prefills the whole conversation, whichever is faster. The TTFT is therefore given by
\begin{equation}\label{eq:t2}
T_{s}^{(2)} = \min\Big\{T_{s}^{(0)},\ \big[\Tmg_{s}(h_{s})-(\tau_{s}-\tho_{s})\big]^{+} + T_{s}^{(1)}\Big\}.
\end{equation}
Without room at the new ES, the KV cache stays at ES $c_{s}$. When the next prompt arrives, the new ES either fetches the cache over the backhaul and loads it, or prefills the whole conversation, whichever is faster, as in~\cite{11738728}. The TTFT is therefore expressed as
\begin{equation}\label{eq:t3}
T_{s}^{(3)} = \min\big\{T_{s}^{(0)},\ \Tmg_{s}(h_{s})+T_{s}^{(1)}\big\}.
\end{equation}
Finally, a unit at the new ES alone does not help session $s$, because its KV cache is evicted at ES $c_{s}$. We denote by $\Delta_{s}^{(k)}=T_{s}^{(0)}-T_{s}^{(k)}$, $k\in\{1,2,3\}$, the TTFT saving of case $k$ with respect to a full prefill. Every case of~\eqref{eq:t1}--\eqref{eq:t3} contains $T_{s}^{(0)}$ as an option, so $\Delta_{s}^{(k)}\geq 0$, and $\Delta_{s}^{(2)}\geq\Delta_{s}^{(3)}$ because $[\,\cdot\,]^{+}\leq\Tmg_{s}(h_{s})$.

\subsection{Mobility and Handover Model}
We model the road as a line on which every cell covers an interval of length $D_{\mathrm{c}}$, the spacing of the RSUs, and the ESs of $\cJ$ are numbered in the order of their cells. The vehicle of session $s$ moves at speed $v_{s}$ in m/s in direction $d_{s}\in\{-1,+1\}$ along the road, and at the end of the last answer it is at distance $x_{s}\in[0,D_{\mathrm{c}})$ from the boundary at which it entered its cell. The number of cell boundaries that the vehicle crosses before the next turn is given by
\begin{equation}\label{eq:nho}
H_{s} = \Big\lfloor\frac{x_{s}+v_{s}\tau_{s}}{D_{\mathrm{c}}}\Big\rfloor.
\end{equation}
For $H_{s}\geq 1$, which requires $v_{s}>0$, the $k$th handover occurs at
\begin{equation}\label{eq:tk}
t_{s,k} = \frac{D_{\mathrm{c}}-x_{s}+(k-1)D_{\mathrm{c}}}{v_{s}},\ k=1,\dots,H_{s}.
\end{equation}
The next turn is served by ES $f_{s}=c_{s}+d_{s}H_{s}$. For $H_{s}\geq 1$, the migration distance is $h_{s}=H_{s}$ and the last handover occurs at $\tho_{s}=t_{s,H_{s}}$. For $H_{s}=0$, only the local-cache case applies. The LSP does not know $x_{s}$ in advance and models it as uniformly distributed on $[0,D_{\mathrm{c}})$. A fast vehicle with a long think time often crosses several cells. With $D_{\mathrm{c}}=500$~m and the think times of Section~\ref{sec:results}, a vehicle at 28~m/s crosses two or more boundaries before \hoTwoFast\,\% of its turns that fall in the epoch, so the model tracks the whole path of the vehicle instead of a single handover. When $f_{s}$ lies outside the segment, the next turn is served by an ES that the auction does not sell, and the session contributes no value to the units of the segment.

The LSP predicts the direction of travel $\hat{d}_{s}$ of each vehicle from its position and heading, and a prediction is correct with probability $q_{s}$. The LSP can reserve migration room for session $s$ only at the next two ESs along the predicted direction, $\hat{\jmath}_{s}^{(k)}=c_{s}+k\hat{d}_{s}$, $k\in\{1,2\}$, when they lie in the segment. The migration policy is simple. Whenever the vehicle enters an ES that holds room for session $s$, ES $c_{s}$ starts sending the KV cache to that ES and abandons any transfer that it started at an earlier handover. The copy at ES $c_{s}$ stays in its unit until the end of the epoch. Room at hop $k$ therefore pays off exactly when the vehicle makes $k$ handovers in the predicted direction, and a wrong prediction falls back to the on-demand fetch of~\eqref{eq:t3}. A vehicle in slow urban traffic seldom crosses more than one cell boundary between two turns, while a vehicle on a highway often crosses two or more.

\subsection{Valuation of KV Units}\label{sec:valuation}
The value of a KV unit to an LSP comes from the TTFT it saves. We use the $\alpha$-fair function, as in~\cite{10255300}, to express the value of a saving $\Delta$ in seconds as
\begin{equation}\label{eq:galpha}
g_{\alpha}(\Delta) = \frac{(1+\Delta/T_{0})^{1-\alpha}-1}{1-\alpha},
\end{equation}
where $\alpha\in[0,1)$ sets how fast the marginal value of a saving decreases and $T_{0}$ denotes a reference latency in seconds. The function is increasing and concave, strictly concave for $\alpha\in(0,1)$, so the first part of a saving, which moves the TTFT toward the level users notice, is worth more than the rest.

The LSP decides which of its sessions use its units. Let $a_{s}\in\{0,1\}$ indicate that the KV cache of session $s$ is kept at its serving ES, and $z_{s}^{(k)}\in\{0,1\}$ indicate that room for session $s$ is reserved at $\hat{\jmath}_{s}^{(k)}$, $k\in\{1,2\}$. A session counts toward the value of the epoch only if its next turn arrives within the epoch, $\tau_{s}\leq\Tep$, at an ES of the segment, $f_{s}\in\cJ$. Let $E_{s}=\ind\{\tau_{s}\leq\Tep,\ f_{s}\in\cJ\}$ denote this event. The value of session $s$ with its cache kept at ES $c_{s}$ and no room elsewhere is given by
\begin{align}\label{eq:w0}
w_{s}^{0} = \beta_{i}\,\E\Big[E_{s}\Big(&\ind\{H_{s}=0\}\,g_{\alpha}\big(\Delta_{s}^{(1)}\big) \nonumber\\
&+ \ind\{H_{s}\geq 1\}\,g_{\alpha}\big(\Delta_{s}^{(3)}\big)\Big)\Big],
\end{align}
where $\beta_{i}$ denotes the monetary value that LSP $i$ earns per unit of $g_{\alpha}$, and the expectation is over the think time $\tau_{s}$, the prompt length $\ell_{s}$, the position $x_{s}$, and the direction $d_{s}$, given the information of the LSP at bid time, including $\hat{d}_{s}$. Room at hop $k$ replaces the on-demand fetch by the proactive migration when the vehicle makes exactly $k$ handovers in the predicted direction, and its value is given by
\begin{align}\label{eq:uk}
u_{s}^{(k)} = \beta_{i}\,\E\Big[&E_{s}\,\ind\{H_{s}=k,\ d_{s}=\hat{d}_{s}\} \nonumber\\
&\times\Big(g_{\alpha}\big(\Delta_{s}^{(2)}\big)-g_{\alpha}\big(\Delta_{s}^{(3)}\big)\Big)\Big]\geq 0.
\end{align}
The events $\{H_{s}=1\}$ and $\{H_{s}=2\}$ are disjoint, so the expected value of session $s$ in the epoch is expressed as
\begin{equation}\label{eq:ws}
w_{s}\big(a_{s},z_{s}^{(1)},z_{s}^{(2)}\big) = a_{s}\Big(w_{s}^{0}+\sum_{k=1}^{2}z_{s}^{(k)}u_{s}^{(k)}\Big).
\end{equation}

Let $\cP$ denote the set of nonempty subsets of $\cJ$, which are the bundles of ESs that an LSP can win. When LSP $i$ holds one unit at each ES of a bundle $S\in\cP$, it assigns its sessions to these units so as to maximize its value. Let $\cS_{i,j}=\{s\in\cS_{i}:c_{s}=j\}$ denote the sessions of LSP $i$ served by ES $j$, and $\hat{\cS}_{i,j}^{(k)}=\{s\in\cS_{i}:\hat{\jmath}_{s}^{(k)}=j\}$ the sessions whose room at hop $k$ would be at ES $j$. The valuation of LSP $i$ for bundle $S$ is therefore given by
\begin{subequations}\label{eq:VS}
\begin{align}
V_{i}(S) = \max_{\{a_{s},z_{s}^{(k)}\}}\ & \sum_{s\in\cS_{i}} w_{s}\big(a_{s},z_{s}^{(1)},z_{s}^{(2)}\big) \label{eq:VSa}\\
\text{s.t.}\ & a_{s}\leq\ind\{c_{s}\in S\},\ \forall s\in\cS_{i}, \label{eq:VSb}\\
& z_{s}^{(k)}\leq a_{s}\,\ind\{\hat{\jmath}_{s}^{(k)}\in S\},\ \forall s,\ k\in\{1,2\}, \label{eq:VSm}\\
& \sum_{s\in\cS_{i,j}}a_{s}L_{s} + \sum_{k=1}^{2}\sum_{s\in\hat{\cS}_{i,j}^{(k)}}z_{s}^{(k)}L_{s}\leq Q,\nonumber\\
&\qquad \forall j\in S, \label{eq:VSc}
\end{align}
\end{subequations}
with $V_{i}(\emptyset)=0$. Constraint~\eqref{eq:VSb} allows a session to keep its cache only at its own serving ES, and~\eqref{eq:VSm} allows it to reserve room only at the next two ESs along its predicted direction, in both cases only when the bundle contains that ES. Constraint~\eqref{eq:VSc} limits the KV tokens kept or reserved in each unit to the unit size $Q$. Problem~\eqref{eq:VS} is a small binary program that each LSP solves exactly on its own data with an integer-programming solver.

\begin{proposition}\label{prop:val}
Suppose that every unit has its own capacity $Q$ in~\eqref{eq:VSc} and that the values $w_{s}^{0}$ and $u_{s}^{(k)}$ do not depend on the assignment of the other sessions. Then $V_{i}$ is monotone and superadditive, that is, $V_{i}(S_{1}\cup S_{2})\geq V_{i}(S_{1})+V_{i}(S_{2})$ for disjoint bundles $S_{1}$ and $S_{2}$. If $v_{s}=0$ for all $s\in\cS_{i}$, then $V_{i}(S)=\sum_{j\in S}V_{i}(\{j\})$ for every $S\in\cP$.
\end{proposition}
\begin{IEEEproof}
A feasible assignment for $S$ is feasible for every $S'\supseteq S$, so $V_{i}$ is monotone. An assignment that is feasible for $S_{1}$ keeps caches and reserves rooms only at ESs of $S_{1}$, and it uses only sessions served by ESs of $S_{1}$, by~\eqref{eq:VSb} and~\eqref{eq:VSm}. The optimal assignments for $S_{1}$ and $S_{2}$ therefore use disjoint sets of sessions and the capacity of disjoint sets of ESs. Their union satisfies~\eqref{eq:VSb}--\eqref{eq:VSc} for $S_{1}\cup S_{2}$, and its value is $V_{i}(S_{1})+V_{i}(S_{2})$ because~\eqref{eq:ws} is separable over sessions. If $v_{s}=0$, then $H_{s}=0$ by~\eqref{eq:nho}, so $u_{s}^{(k)}=0$ by~\eqref{eq:uk}, the rooms do not change the objective, and~\eqref{eq:VS} separates over the ESs of $S$.
\end{IEEEproof}

The inequality of Proposition~\ref{prop:val} can be strict if the union of optimal assignments admits an additional migration reservation with positive value and sufficient destination capacity. Handover thus induces complementarity between KV units at nearby ESs, including those two hops apart. The proposition assumes fixed effective transfer rates and separable session values. Endogenous backhaul contention may violate separability, so the result does not extend directly to jointly scheduled migrations. Section~\ref{sec:results} examines the sensitivity to the effective transfer rate $\rbh$.

The parameters that determine $V_{i}$, namely $L_{s}$, the distributions of $\tau_{s}$ and $\ell_{s}$, $v_{s}$, $\hat{d}_{s}$, $q_{s}$, and $\beta_{i}$, are private information of LSP $i$. The ECP does not observe them, but it knows their statistics from past epochs. We call the vector of bundle values $\bt_{i}=\big(V_{i}(S)\big)_{S\in\cP}$ the type of LSP $i$, and the ECP models $\bt_{i}$ as drawn from a distribution $F_{i}$. Sessions of different LSPs are independent, so the types of different LSPs are independent. The distributions are not identical, because LSPs differ in the context lengths and the speeds of their vehicles. Let $\cV_{i}\subset\mathbb{R}_{+}^{|\cP|}$ denote the set of monotone and superadditive bundle-value vectors. By Proposition~\ref{prop:val}, every type that~\eqref{eq:VS} can produce lies in $\cV_{i}$, but $\cV_{i}$ also contains vectors that no session data produce. The auction accepts any bid in $\cV_{i}$, so the misreports considered in Sections~\ref{sec:algo} and~\ref{sec:results} range over this larger set. An ECP that runs the radio access network sees handovers only after they happen, so the types remain private.

\subsection{Auction Model}
At the start of each epoch, every LSP $i$ submits a bid $\bb_{i}\in\cV_{i}$, which is a reported type and may differ from $\bt_{i}$. Let $\bb=(\bb_{1},\dots,\bb_{N})$ denote the bid profile and $\bb_{-i}$ the bids of all LSPs except LSP $i$. An auction consists of an allocation rule and a payment rule. The allocation rule gives $x_{i,S}(\bb)\in[0,1]$, the probability that LSP $i$ wins bundle $S\in\cP$, and the payment rule gives $p_{i}(\bb)\geq 0$, the payment of LSP $i$ to the ECP. Randomized allocations are allowed, as in~\cite{3470442,10255300}, and they are implemented as lotteries over integral allocations in Section~\ref{sec:algo}. Before running the auction, the ECP applies a monotone and superadditive closure to nonnegative bids, which leaves bids already in $\cV_{i}$ unchanged. The mechanism accepts reports in $\cV_{i}$, whereas the regret estimator of Section~\ref{sec:training} searches a bounded subset of this domain. Every implementable allocation satisfies the marginal constraints
\begin{subequations}\label{eq:feas}
\begin{align}
&\sum_{S\in\cP}x_{i,S}(\bb)\leq 1,\ \forall i\in\cN, \label{eq:feasa}\\
&\sum_{i\in\cN}\sum_{S\in\cP:\,j\in S}x_{i,S}(\bb)\leq K_{j},\ \forall j\in\cJ, \label{eq:feasb}
\end{align}
\end{subequations}
where the constraints bound the expected allocations of each LSP and ES. Let $\cA$ denote the set of integral allocations $a=(a_{i})_{i\in\cN}$ with $a_{i}\in\cP\cup\{\emptyset\}$ and $\sum_{i\in\cN}\ind\{j\in a_{i}\}\leq K_{j}$ for every $j\in\cJ$. We define the set of implementable allocation marginals as $\mathcal{X}=\operatorname{conv}\{(\ind\{a_{i}=S\})_{i\in\cN,S\in\cP}:a\in\cA\}$. Membership in $\mathcal{X}$ implies~\eqref{eq:feas}, but the converse need not hold. The expected utility of LSP $i$ with type $\bt_{i}$ under the bid profile $\bb$ is defined as
\begin{equation}\label{eq:util}
u_{i}(\bt_{i};\bb) = \sum_{S\in\cP}x_{i,S}(\bb)\,V_{i}(S) - p_{i}(\bb),
\end{equation}
and the revenue of the ECP is given by
\begin{equation}\label{eq:rev}
\Pi(\bb) = \sum_{i\in\cN}p_{i}(\bb).
\end{equation}
The LSPs are risk neutral, and~\eqref{eq:util} is the utility in expectation over the lottery, while the bundle values $V_{i}(S)$ already average over the session uncertainty. The payment $p_{i}(\bb)$ is charged when the auction runs, before the allocation is drawn, as the price of taking part in the lottery. We therefore distinguish two forms of individual rationality (IR). IR in expectation over the lottery requires $u_{i}(\bt_{i};(\bt_{i},\bb_{-i}))\geq 0$ for a truthful own report, with the expectation taken over the allocation lottery. IR for each allocation outcome requires that the value of every drawn bundle cover the payment, which a charge collected before the draw cannot give when the draw leaves LSP $i$ without a bundle.

The formulation admits any $K_{j}$, and the experiments of Section~\ref{sec:results} use one unit per ES, which makes the units scarce.

\section{Problem Formulation}\label{sec:problem}
This section formulates the revenue maximization problem of the ECP, discusses its structure, and recasts it as a learning problem over sampled types.

\subsection{Revenue Maximization Problem}
The ECP designs the allocation and payment rules to maximize its expected revenue while keeping the LSPs truthful, willing to participate, and within their budgets. Let $\bt=(\bt_{1},\dots,\bt_{N})$ denote the type profile, drawn from $F=F_{1}\times\cdots\times F_{N}$. The problem is formulated as follows:
\begin{subequations}\label{eq:P1}
\begin{align}
\text{(P1)}\ \max_{\bx,\bp}\ & \E_{\bt\sim F}\big[\Pi(\bt)\big] \label{eq:P1obj}\\
\text{s.t.}\ & u_{i}(\bt_{i};(\bt_{i},\bb_{-i}))\geq u_{i}(\bt_{i};(\bb_{i}',\bb_{-i})),\nonumber\\
&\qquad \forall i\in\cN,\ \bt_{i},\bb_{i}'\in\cV_{i},\ \bb_{-i}, \label{eq:P1ic}\\
& u_{i}(\bt_{i};\bt)\geq 0,\ \forall i\in\cN,\ \bt, \label{eq:P1ir}\\
& p_{i}(\bb)\leq B_{i},\ \forall i\in\cN,\ \bb, \label{eq:P1bg}\\
& \bx(\bb)\in\mathcal{X},\ p_{i}(\bb)\geq 0,\ \forall i\in\cN,\ \bb. \label{eq:P1feas}
\end{align}
\end{subequations}
Constraint~\eqref{eq:P1ic} is the IC constraint in its dominant-strategy form, which makes the auction dominant-strategy incentive compatible (DSIC): whatever the other LSPs bid, no LSP gains by reporting a type other than its own. Problem (P1) is the ideal design problem. The learned auction of Section~\ref{sec:algo} approximates it from samples and measures, rather than certifies, the violation of~\eqref{eq:P1ic}. Constraint~\eqref{eq:P1ir} is the IR constraint in expectation over the lottery, required for every type profile. It keeps every LSP willing to join the auction. Constraint~\eqref{eq:P1bg} is the BG constraint, which keeps every payment within the budget of its LSP. Constraint~\eqref{eq:P1feas} ensures that the allocation admits a lottery over supply-feasible integral outcomes for every report profile. In (P1), $\bt$ ranges over the true type profiles, and $\bb$ and $\bb_{-i}$ range over the accepted report profiles. The decision variables of (P1) are functions of the type profile, which lives in a space of dimension $N|\cP|=N(2^{J}-1)$, so (P1) is an infinite-dimensional problem with a continuum of IC constraints.

\subsection{Structure of the Problem}
With one ES, one unit, and no binding budget, (P1) reduces to the setting of~\cite{myerson1981optimal}, whose optimal auction gives the unit to the LSP with the largest nonnegative ironed virtual value. With bundles of units at several ESs and binding budgets, no analytical solution of (P1) is known, because the optimal design of multi-item auctions is open even without budgets~\cite{3470442}. The VCG auction~\cite{vickrey1961,clarke1971multipart,groves1973incentives} satisfies~\eqref{eq:P1ic} and~\eqref{eq:P1ir}, but it maximizes the welfare rather than the revenue, its payments ignore the budgets, and with complements it can raise little revenue. For example, with two neighboring ESs, an LSP that values only the pair, and two LSPs that each value one unit, all at the same value, VCG gives the units to the single-unit LSPs at a price of zero. Clipping the VCG payments at the budgets also breaks its IC. A revenue-maximizing auction for this market must therefore handle bundle values, budgets, and asymmetric type distributions together.

\subsection{Learning-Based Reformulation}
Following~\cite{3470442,3237383,10255300}, we parameterize the allocation and payment rules by neural networks with weights $\bm{\theta}$. We then replace the expectations in (P1) by averages over a training set $\cT=\{\bt^{(1)},\dots,\bt^{(|\cT|)}\}$ of type profiles sampled from $F$. The allocation network outputs $x_{i,S}^{\bm{\theta}}$ and the payment network outputs $p_{i}^{\bm{\theta}}$, and their output layers enforce~\eqref{eq:P1feas}, as described in Section~\ref{sec:algo}. The violation of IC is measured by the sample-average regret of LSP $i$ against truthful opponents, which is defined as
\begin{align}\label{eq:rgt}
\mathrm{rgt}_{i}(\bm{\theta}) = \frac{1}{|\cT|}\sum_{k=1}^{|\cT|}\Big(&\sup_{\bb_{i}'\in\cV_{i}}u_{i}\big(\bt_{i}^{(k)};(\bb_{i}',\bt_{-i}^{(k)})\big) \nonumber\\
&-u_{i}\big(\bt_{i}^{(k)};\bt^{(k)}\big)\Big),
\end{align}
which is the average utility that LSP $i$ could gain by its best unilateral misreport when the other LSPs bid truthfully. Training and evaluation replace the inner maximum by the largest gain that the attacks of Section~\ref{sec:training} find. Constraint~\eqref{eq:P1ic} requires more, namely no gain against every bid profile of the other LSPs, and Section~\ref{sec:results} therefore also measures the regret against shaded and strategic opponents. The IR and BG violations are measured by the penalties defined as
\begin{align}
\mathrm{irp}_{i}(\bm{\theta}) &= \frac{1}{|\cT|}\sum_{k=1}^{|\cT|}\big[-u_{i}\big(\bt_{i}^{(k)};\bt^{(k)}\big)\big]^{+}, \label{eq:irp}\\
\mathrm{bgp}_{i}(\bm{\theta}) &= \frac{1}{|\cT|}\sum_{k=1}^{|\cT|}\big[p_{i}^{\bm{\theta}}\big(\bt^{(k)}\big)-B_{i}\big]^{+}, \label{eq:bgp}
\end{align}
and the empirical revenue is given by $\hat{\Pi}(\bm{\theta})=\frac{1}{|\cT|}\sum_{k=1}^{|\cT|}\sum_{i\in\cN}p_{i}^{\bm{\theta}}(\bt^{(k)})$. The penalties are nonnegative. A zero IR or BG penalty establishes the corresponding constraint on every training profile. Zero exact regret establishes the absence of profitable unilateral deviations against truthful opponents on those profiles, whereas zero attack-estimated regret only indicates that the tested deviations found no improvement. Neither establishes DSIC. The sampled learning problem is formulated as follows:
\begin{subequations}\label{eq:P2}
\begin{align}
\text{(P2)}\ \min_{\bm{\theta}}\ & -\hat{\Pi}(\bm{\theta}) \label{eq:P2obj}\\
\text{s.t.}\ & \mathrm{rgt}_{i}(\bm{\theta})=0,\ \forall i\in\cN, \label{eq:P2ic}\\
& \mathrm{irp}_{i}(\bm{\theta})=0,\ \forall i\in\cN, \label{eq:P2ir}\\
& \mathrm{bgp}_{i}(\bm{\theta})=0,\ \forall i\in\cN. \label{eq:P2bg}
\end{align}
\end{subequations}
Problem (P2) is nonconvex in $\bm{\theta}$, and every evaluation of~\eqref{eq:rgt} requires an inner supremum over misreports, which is itself nonconvex. In~\cite{3470442}, the regret on the samples was shown to control the expected regret under $F$ up to a generalization error that shrinks with the number of samples, for an exact inner supremum and a bounded class of networks. The inner supremum~\eqref{eq:rgt} is solved here only approximately, by the attacks of Section~\ref{sec:training}, so we assess the learned auction by its regret on held-out profiles under stronger attacks than those used in training. A zero training regret alone does not establish DSIC for the type distribution.

\section{Handover-Aware KV Auction}\label{sec:algo}
This section presents the proposed handover-aware KV auction (HA-KVA). It first describes the output layers, which satisfy the supply, BG, and expected IR constraints for any input, and the residual structure of the networks. It then describes how the regret is estimated and how the networks are trained, and it ends with the complexity and the deployment of the auction.

\subsection{Lottery Allocation and Budget-Capped Payments}
HA-KVA takes the bundle bids of all LSPs and their budgets as input, so that it can price the complementarity of~\eqref{eq:VS}. The bids are divided by a scale $\bar{V}$, the 99.9th percentile of the largest bundle value in the training set, and the input vector has $N|\cP|+N$ entries. HA-KVA has an allocation network and a payment network, and their output layers are built so that every output satisfies the supply, BG, and expected IR constraints whatever the weights are.

The allocation network outputs a lottery over integral allocations. Each allocation $a\in\cA$ of Section~\ref{sec:model} assigns at most one bundle to each LSP and respects the supply of every ES. The network gives a score $\sigma_{a}$ for every $a\in\cA$, and a softmax turns the scores into lottery probabilities, which are given by
\begin{equation}\label{eq:lottery}
\pi_{a} = \frac{e^{\sigma_{a}}}{\sum_{a'\in\cA}e^{\sigma_{a'}}},\ a\in\cA.
\end{equation}
The ECP draws one allocation from this lottery, so the probability that LSP $i$ wins bundle $S$ is expressed as
\begin{equation}\label{eq:xmarg}
x_{i,S} = \sum_{a\in\cA:\,a_{i}=S}\pi_{a}.
\end{equation}
Every allocation in $\cA$ meets the supply of every ES, so~\eqref{eq:feas} holds for any weights, and it holds not only in expectation but for every drawn allocation. The combinatorial layer of~\cite{3470442} bounds each marginal separately, and with overlapping bundles such marginals can satisfy~\eqref{eq:feas} without being reachable by any lottery over integral allocations. For example, three LSPs that each win a different pair of three ESs with probability 0.5 use each ES with probability 1, while at most one pair can be served at a time. The output layer~\eqref{eq:lottery} rules out such allocations, at the cost of an output size of $|\cA|$, which is $(N+1)^{J}=125$ for four LSPs, three ESs, and one unit per ES.

The payment network outputs a fraction $\varrho_{i}\in(0,1)$ for each LSP through a sigmoid layer. The payment of LSP $i$ is the fraction $\varrho_{i}$ of the smaller of its reported expected value and its budget, which is given by
\begin{equation}\label{eq:hpay}
p_{i}(\bb) = \varrho_{i}(\bb)\,\min\Big\{\sum_{S\in\cP}x_{i,S}(\bb)\,b_{i,S},\ B_{i}\Big\},
\end{equation}
where $b_{i,S}$ denotes the bid of LSP $i$ for bundle $S$. For a truthful LSP, the payment never exceeds its expected value over the lottery, so~\eqref{eq:P1ir} holds in expectation over the lottery, and it never exceeds its budget, so~\eqref{eq:P1bg} holds for every bid and every drawn allocation. The IR and BG penalties~\eqref{eq:irp} and~\eqref{eq:bgp} are therefore zero for every weight vector and every profile, and not only on average over the training set, as with the penalty approach of~\cite{10255300}. Problem (P2) then reduces to revenue maximization under the regret constraints~\eqref{eq:P2ic}. An LSP may pay without receiving a bundle, because the payment precedes the lottery draw. The mechanism therefore assumes risk-neutral LSPs that accept a stochastic allocation, rather than guaranteeing IR for each allocation outcome. A winner-contingent alternative charges $\varrho_{i}(\bb)\min\{b_{i,S},B_{i}\}$ upon receiving bundle $S$ and zero otherwise. For a truthful LSP, it guarantees IR for each allocated bundle under the modeled expected bundle values. Section~\ref{sec:results} evaluates this alternative on the trained networks without retraining.

\subsection{Residual Structure}
HA-KVA uses a residual structure to separate singleton information from additional bundle information. Each lottery score $\sigma_{a}$ and payment logit of $\varrho_{i}$ is the sum of two terms. The first term is produced by a fully connected network that receives only the singleton bids $b_{i,\{j\}}$ and the budgets. The second term receives all bundle bids and the budgets, with its output layer initialized at zero. Both terms use $N_{\mathrm{hl}}$ hidden layers of $W_{\mathrm{hl}}$ neurons with tanh activations and are trained jointly under the same objective. At initialization, the lottery scores and payment fractions depend only on singleton bids, although the payment cap in~\eqref{eq:hpay} still uses bundle bids. The handover-blind benchmark removes the bundle-dependent term and builds additive bundle bids from the singleton reports for both the lottery and the payment. Section~\ref{sec:results} also evaluates a full-bundle network without the residual path to distinguish the benefit of bundle information from that of the architecture.

\subsection{Regret Estimation and Training}\label{sec:training}
The regret~\eqref{eq:rgt} contains a maximization over misreports, which we approximate by two kinds of attacks. The first kind is gradient ascent. For each training profile and each LSP $i$, a misreport $\bb_{i}'$ is kept across iterations, as in~\cite{3470442}. It starts at the truthful bid with every entry scaled by an independent random factor in $[0.5,1.5]$. Each time the profile is drawn, the misreport is updated by $N_{\mathrm{mis}}$ Adam steps~\cite{kingma2015adam} with step size $\varsigma$ on the utility $u_{i}(\bt_{i};(\bb_{i}',\bt_{-i}))$. After each step, the misreport is clipped to $[0,\bar{V}]^{|\cP|}$ and mapped back to the set of monotone and superadditive bids. The map visits the bundles in increasing size and raises the value of each bundle to the largest of its own value, the values of its sub-bundles, and the sums over its splits into two sub-bundles. If an entry then exceeds $\bar{V}$, the whole vector is scaled down, which keeps it monotone and superadditive. The resulting candidates belong to $\cV_{i}\cap[0,\bar{V}]^{|\cP|}$, so the search need not recover profitable deviations outside this bounded region. Because the ECP applies the same closure to every bid, a bid outside $\cV_{i}$ has the effect of its closure, and the measured regret relies on this bid validation. Without it, the attacks find a regret of \mcRgtFreeHA\ for HA-KVA in the default market, about \mcRgtFreeShareHA\,\% of its revenue.

The second kind of attack is shading, which reaches large uniform cuts that a gradient attack started at the truthful bid can miss. In each iteration, every LSP also tries $N_{\mathrm{sh}}$ misreports that scale its whole truthful bid by independent factors drawn uniformly from $[0.3,1]$. The estimated regret is the largest nonnegative utility gain found among the tested misreports, including the truthful bid.

We solve (P2) by the augmented Lagrangian method, as in~\cite{3470442,10255300}. The loss function is defined as
\begin{equation}\label{eq:alm}
\mathcal{L}(\bm{\theta};\bm{\lambda}) = -\hat{\Pi}(\bm{\theta}) + \sum_{i\in\cN}\lambda_{i}\,\mathrm{rgt}_{i}(\bm{\theta}) + \frac{\gamma}{2}\sum_{i\in\cN}\mathrm{rgt}_{i}(\bm{\theta})^{2},
\end{equation}
where $\bm{\lambda}=(\lambda_{1},\dots,\lambda_{N})$ denotes the Lagrange multipliers of the regret constraints and $\gamma>0$ the weight of the quadratic penalty. The weights are updated by Adam steps on~\eqref{eq:alm} over minibatches, and every $T_{\lambda}$ iterations the multipliers are updated as
\begin{equation}\label{eq:lam}
\lambda_{i}\leftarrow\lambda_{i}+\gamma\,\mathrm{rgt}_{i}(\bm{\theta}),\ \forall i\in\cN.
\end{equation}
The weight $\gamma$ trades revenue against regret, and we select it on a validation set by the revenue minus the regret, a heuristic score described in Section~\ref{sec:results}. Algorithm~\ref{alg:hakva} summarizes the training, and Fig.~S2 of the supplementary material shows the training curves.

\begin{algorithm}[t]
\caption{Training of HA-KVA}\label{alg:hakva}
\KwIn{Training set $\cT$ of bundle-value profiles, budgets $\{B_{i}\}$, supplies $\{K_{j}\}$, $N_{\mathrm{hl}}$, $W_{\mathrm{hl}}$, $\gamma$, $T_{\lambda}$, $N_{\mathrm{mis}}$, $N_{\mathrm{sh}}$, $\varsigma$, learning rate $\xi$, number of iterations $I$}
\KwOut{Weights $\bm{\theta}$ of the allocation and payment networks}
Initialize $\bm{\theta}$ with zero output layers in the bundle terms, set $\bm{\lambda}=\mathbf{0}$, and initialize one misreport per profile and LSP near the truthful bid\;
\For{$n=1,\dots,I$}{
Draw a minibatch $\cT_{\mathrm{b}}\subset\cT$ and load the stored misreports $\bb_{i}'$ of its profiles\;
\For{$r=1,\dots,N_{\mathrm{mis}}$}{
Update every $\bb_{i}'$ by one Adam step with step size $\varsigma$ on $u_{i}(\bt_{i};(\bb_{i}',\bt_{-i}))$, clip it, and map it to $\cV_{i}$\;
}
Store the updated misreports and draw $N_{\mathrm{sh}}$ shading misreports per profile and LSP\;
Compute $x_{i,S}$ by~\eqref{eq:lottery} and~\eqref{eq:xmarg}, $p_{i}$ by~\eqref{eq:hpay}, $\hat{\Pi}$, and $\mathrm{rgt}_{i}$ by~\eqref{eq:rgt} over all misreports\;
Update $\bm{\theta}$ by one Adam step with learning rate $\xi$ on~\eqref{eq:alm}\;
\If{$n$ is a multiple of $T_{\lambda}$}{Update $\bm{\lambda}$ by~\eqref{eq:lam}\;}
}
\end{algorithm}

\subsection{Complexity and Deployment}
HA-KVA is trained offline and runs online once per epoch. Online, it runs one forward pass of its networks. With $N_{\mathrm{hl}}\geq 1$ hidden layers, the input layers cost $\mathcal{O}(N2^{J}W_{\mathrm{hl}})$ operations, the hidden layers $\mathcal{O}(N_{\mathrm{hl}}W_{\mathrm{hl}}^{2})$, and the lottery layer $\mathcal{O}(|\cA|W_{\mathrm{hl}})$. With one unit per ES, $|\cA|=(N+1)^{J}$, and in general $|\cA|$ grows exponentially with the number of ESs. The marginals~\eqref{eq:xmarg} cost $\mathcal{O}(|\cA|N)$ more. Each LSP computes its $2^{J}-1$ bundle values by~\eqref{eq:VS} from its own session data. Offline, one training iteration costs $N_{\mathrm{mis}}+N_{\mathrm{sh}}+1$ forward passes over $N|\cT_{\mathrm{b}}|$ profiles, because every LSP needs its own misreports.

Because $|\cP|$ and $|\cA|$ grow exponentially with $J$, the ECP groups its ESs into short road segments of a few consecutive ESs and runs one auction per segment. A segment of three ESs with one unit each keeps the bundle space at 7 bundles and the lottery at 125 allocations. Table~S1 of the supplementary material reports the measured costs of larger segments and markets on one CPU core, without training these configurations, which take \scLatDef~ms per auction and \scIterDef~s per training iteration in the default configuration. The lottery grows from 125 allocations to \scAFiveSix\ for five ESs and six LSPs, where one auction still takes \scLatFiveSix~ms and one training iteration \scIterFiveSix~s. A vehicle that crosses into the next segment leaves the market of its first segment, and its value is lost to both auctions. On a six-ES road, two independent three-ES segments keep \ptKeepAll\,\% of the value that one six-ES segment would sell, with a loss of \ptLossMin\,\% to \ptLossMax\,\% per LSP that grows with the speed of its vehicles. The ECP can retrain HA-KVA offline when the traffic or the session statistics change.

\section{Simulation Results}\label{sec:results}
In this section, we present simulation results to evaluate the performance of HA-KVA on a road segment with three roadside ESs, in a default market and under sweeps of the vehicle speed, the budgets, the backhaul rate, and the think time. Table~\ref{tab:param} summarizes the configuration. The LLM has the layer, head, and dimension sizes of the 8B model of~\cite{grattafiori2024llama3} in 16-bit precision, so that $\kappa=128$~KiB per token by~\eqref{eq:kappa}, and each ES has the dense 16-bit tensor rate of an NVIDIA L4~\cite{nvidia2023l4}. A full prefill of a 6000-token conversation with a 300-token prompt then takes 1.54~s by~\eqref{eq:t0}, a turn with the cache kept at the serving ES takes 0.12~s by~\eqref{eq:t1}, and the migration of the cache over a 1~Gb/s backhaul takes 6.3~s by~\eqref{eq:tmg}.

\begin{table}[t]
\centering
\caption{Simulation configuration.}
\label{tab:param}
\renewcommand{\arraystretch}{1.05}
\footnotesize
\begin{tabular}{|p{3.6cm}|p{4.2cm}|}
\hline
\textbf{Parameter} & \textbf{Value} \\
\hline
LLM, $n_{\mathrm{L}}$, $n_{\mathrm{KV}}$, $d_{\mathrm{h}}$, $\zeta$ & 32, 8, 128, 2~bytes~\cite{grattafiori2024llama3} \\
$N_{\mathrm{p}}$, $d_{\mathrm{a}}$ & $7.0\times10^{9}$, 4096 \\
GPU rate $C$, fraction $\eta$ & 121~TFLOP/s~\cite{nvidia2023l4}, 0.5 \\
Load rate $\rld$ & 20~GB/s \\
Backhaul $\rbh$, $\dbh$ & 1~Gb/s, 5~ms \\
Segment, cell length $D_{\mathrm{c}}$ & $J=3$ ESs along a road, 500~m \\
LSP speeds & 28, 10, 15, 20~m/s, each times $\mathcal{U}[0.8,1.2]$ per session \\
Direction prediction $q_{s}$ & 0.9 \\
Mean sessions per ES & 4, 4, 8, 3 (Poisson, at most 12) \\
Long-session share, $\beta_{i}$ & 0.9, 0.9, 0.3, 0.9; 1, 1, 1, 1.5 \\
Short sessions & 1 to 3 turns of 284 tokens~\cite{zheng2023lmsys} times $\mathrm{LN}(0,0.6^{2})$, prompt median 70 \\
Long sessions & context $6000\,\mathrm{LN}(0,0.7^{2})$, prompt median 300 \\
Prompt length, think time $\tau_{s}$ & median times $\mathrm{LN}(0,0.8^{2})$, $30\,\mathrm{LN}(0,0.8^{2})$~s \\
Epoch $\Tep$, unit size $Q$ & 60~s, 32768 tokens (4~GiB) \\
$\alpha$, $T_{0}$ & 0.5, 1~s \\
Supply $K_{j}$, budget $B_{i}$ & 1 per ES, $0.5\,\E[V_{i}(\cJ)]$ \\
Profiles & 20000 training, 2000 validation, 4000 test \\
Networks & $N_{\mathrm{hl}}=3$, $W_{\mathrm{hl}}=100$, tanh \\
Training & $I=6000$, $|\cT_{\mathrm{b}}|=256$, $\xi=10^{-3}$, $\gamma\in\{3,10,30\}$ (validation), $T_{\lambda}=100$, $N_{\mathrm{mis}}=25$, $N_{\mathrm{sh}}=4$, $\varsigma=0.02$ \\
\hline
\end{tabular}
\end{table}

The default market has four LSPs of in-vehicle assistants: LSP~1 serves vehicles on a highway, LSP~2 vehicles in urban traffic, LSP~3 a chat application with mostly short sessions, and LSP~4 a premium fleet assistant. The short sessions follow the per-turn token counts of LMSYS-Chat-1M~\cite{zheng2023lmsys}, and the long sessions represent assistants that carry trip plans, documents, or tool outputs in their context. A second market uses the inter-turn times of about 100~s measured in production~\cite{316730}, with a median think time of 100~s and a 180-s epoch. Each LSP computes $w_{s}^{0}$, $u_{s}^{(1)}$, and $u_{s}^{(2)}$ by Monte Carlo averaging over 32 draws per session and solves~\eqref{eq:VS} exactly with the HiGHS mixed-integer solver of SciPy, so the bundle values are monotone and superadditive by Proposition~\ref{prop:val}. The TTFT model is analytical and parameterized by published hardware figures, so it omits scheduling and queueing at the ES, and the sessions are synthetic profiles informed by published workload statistics.

The training, validation, and test profiles are drawn independently, and the budgets are set from the training profiles. The penalty weight $\gamma$ of every learned auction is selected on the validation set of the default market by the largest revenue minus regret over $\gamma\in\{\mcGammaList\}$, which gives $\gamma=\mcGammaHA$ for HA-KVA and the penalty ALM auction and $\gamma=\mcGammaAdd$ for the handover-blind auction. In the default market, HA-KVA, the handover-blind auction, and the penalty ALM auction are trained with \mcNSeeds\ seeds, and the other learned auctions and every auction of the sweeps with 3 seeds. The test regret is measured on 1000 test profiles by a stronger attacker than in training: for each LSP, 200 Adam steps start from the truthful bid and from three random scalings of it, and 21 structured misreports are also tried, namely scalings from 0.25 to 1.5, the additive bid, and two bids that shift value between single-ES values and bundle values. We call revenue minus regret the score, a heuristic summary rather than a bound on the revenue under misreporting, so we also measure that revenue directly: on 500 test profiles, the LSPs play the approximate best responses that the same attacker finds against truthful opponents, one at a time or all at once, and in a stress test they best-respond in turn for three rounds. All revenues and regrets are in the monetary units of $\beta_{i}$. Truthful-bid revenue is evaluated on the 4000 test profiles, the regret and the score on the first 1000 of them, and the strategic revenues on the first 500, so the score and every comparison before and after deviations use the same profiles for all mechanisms. Tables report means over seeds with 95\,\% $t$-intervals. With two seeds per value, HA-KVA earns more and has a lower estimated regret than the handover-blind auction at every $\gamma\in\{\mcGammaList\}$ in the default market (Fig.~S1 of the supplementary material). The selected $\gamma=3$ is the smallest value of the grid.

HA-KVA is compared with seven mechanisms. The handover-blind auction is HA-KVA with its bundle term fixed at zero, so that the LSPs report single-ES values, and both the lottery and the payment cap of~\eqref{eq:hpay} are computed from additive bundle bids built from them, as in the additive design of~\cite{10255300}. It is trained with the additive values that these bids imply, as an ECP that ignores handover would do, and evaluated with the true bundle values. The full-bundle auction without the residual path is the bundle term of HA-KVA alone, trained with the same loss, which isolates the effect of the residual structure. The penalty ALM auction has the residual network of HA-KVA with a ReLU payment layer and enforces IR and BG by augmented-Lagrangian penalties, as in~\cite{10255300}. The RegretNet auction without BG drops the budget cap in~\eqref{eq:hpay}, following~\cite{3470442}. VCG~\cite{vickrey1961,clarke1971multipart,groves1973incentives} charges Clarke payments for the welfare-maximizing allocation, and the clipped VCG caps every payment at the budget. The SA per ES runs a second-price auction for the unit of each ES on the single-ES values with the payments capped at the budgets. Finally, the oracle bound gives the largest revenue that an ECP that knows every type could extract under IR and BG with a lottery over $\cA$.

\begin{figure}[t]
\centering
\includegraphics[width=\columnwidth]{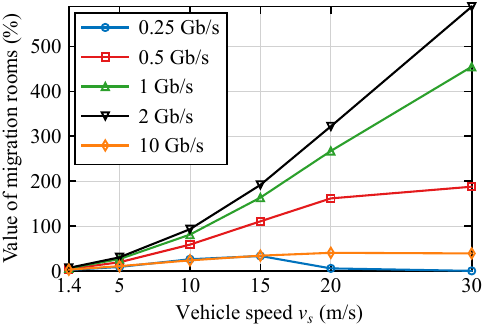}
\caption{Relative value of the migration rooms at the next two ESs, $(u_{s}^{(1)}+u_{s}^{(2)})/w_{s}^{0}$, versus vehicle speed for a 6000-token session with $q_{s}=0.9$ on a long road, for five backhaul rates.}
\label{fig:model}
\end{figure}

Fig.~\ref{fig:model} shows how much the two migration rooms add to the value of a 6000-token session on a long road. At 15~m/s, the rooms add \fgVehOne\,\% to the value of the cache kept at the serving ES at 1~Gb/s and \fgVehTwo\,\% at 2~Gb/s. For backhaul rates from 0.5 to 2~Gb/s, the share grows with the speed, because more vehicles leave their cell before the next prompt and the cache at the old ES then helps only through an on-demand fetch. At 10~Gb/s, the on-demand fetch of~\eqref{eq:t3} takes 0.75~s and recovers more than half of the saving without reserved room, and at 0.25~Gb/s a migration takes about 25~s. Apart from the speed and the think time, the share responds mainly to the direction prediction and the cell length, and little to the prefill efficiency and the loading rate (Section~S-V of the supplementary material).

\begin{table*}[t]
\centering
\caption{Mechanisms in the default market (test profiles, mean $\pm$ 95\,\% confidence interval over seeds for learned auctions). Regrets are summed over the LSPs and found by finite attack searches, which lower-bound the exact regret on the evaluated profiles. The score is revenue minus estimated regret on the same profiles. Strategic revenue is measured under simultaneous approximate best-response deviations. The zero regret of VCG is analytic and ignores the budgets. For clipped VCG and SA per ES, the regret is estimated using structured and random candidate misreports.}
\label{tab:default}
\renewcommand{\arraystretch}{1.05}
\footnotesize
\begin{tabular}{|l|c|c|c|c|c|}
\hline
\textbf{Mechanism} & \textbf{Revenue} & \textbf{Regret} & \textbf{Score} & \textbf{Strategic revenue} & \textbf{BG violation (\%)} \\
\hline
HA-KVA & 4.58 $\pm$ 0.06 & 0.26 $\pm$ 0.13 & 4.33 $\pm$ 0.19 & 4.12 $\pm$ 0.19 & 0.0 \\
Handover-blind & 3.49 $\pm$ 0.05 & 0.30 $\pm$ 0.03 & 3.19 $\pm$ 0.08 & 3.59 $\pm$ 0.05 & 0.0 \\
Penalty ALM & 4.67 $\pm$ 0.04 & 0.12 $\pm$ 0.02 & 4.55 $\pm$ 0.05 & 4.32 $\pm$ 0.09 & 10.2 \\
Full bundle, no residual & 4.62 $\pm$ 0.05 & 0.22 $\pm$ 0.02 & 4.40 $\pm$ 0.03 & 4.21 $\pm$ 0.03 & 0.0 \\
RegretNet, no BG & 5.52 $\pm$ 0.18 & 0.50 $\pm$ 0.14 & 5.05 $\pm$ 0.19 & -- & 25.0 \\
VCG & 4.62 & 0 & 4.61 & 4.62 & 24.0 \\
VCG, clipped & 2.91 & 4.19 & -1.26 & 2.76 & 0.0 \\
SA per ES & 2.79 & 1.49 & 1.28 & 3.10 & 0.0 \\
Oracle bound & 5.24 & -- & -- & -- & 0.0 \\
\hline
\end{tabular}
\end{table*}

\begin{figure*}[t]
\centering
\includegraphics[width=\textwidth]{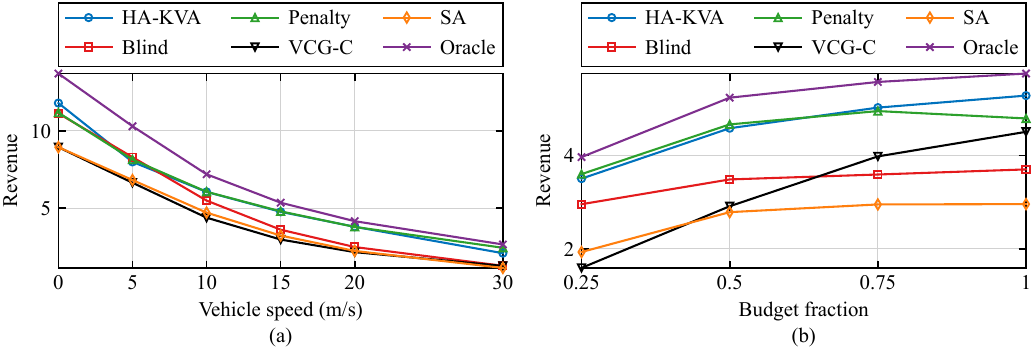}
\caption{Revenue at truthful bids versus (a) the mean vehicle speed, the same for all LSPs, and (b) the budget fraction, $B_{i}/\E[V_{i}(\cJ)]$. The oracle bound assumes that the ECP knows every type.}
\label{fig:sweeps}
\end{figure*}

Table~\ref{tab:default} compares the mechanisms in the default market. At truthful bids, HA-KVA earns \mcHA, which is \mcOracleShare\,\% of the lottery oracle bound, with a regret of \mcRgtShareHA\,\% of its revenue. It earns \mcGainAdd\,\% more than the handover-blind auction, with a paired difference of \mcPairDiff\ per profile and a 95\,\% bootstrap interval of [\mcPairLo, \mcPairHi], and \mcGainAddGthree\,\% more than the handover-blind auction trained with $\gamma=3$, whose validation score is within 0.4\,\% of that of the selected $\gamma$. HA-KVA also earns \mcGainSA\ and \mcGainVCGc\,\% more than the SA per ES and the clipped VCG, which are not IC, since the attacks find misreports that gain \mcRgtSA\ and \mcRgtVCGc\ on average. The penalty ALM auction earns \mcPen\ with a lower regret, but it exceeds the budget of an LSP in \mcBgvPen\,\% of the LSP--profile pairs, and VCG and the RegretNet auction without BG exceed the budgets in \mcBgvVCG\ and \mcBgvNB\,\% of the pairs. The full-bundle auction without the residual path achieves similar measured revenue and regret to HA-KVA, with overlapping confidence intervals, so the results do not establish a performance advantage of the residual architecture. HA-KVA also earns \mcSpdRevGainAtZero\,\% more in the stationary setting (Fig.~\ref{fig:sweeps}), indicating that differences in learned mechanisms can contribute to the revenue gain independently of complementarity. The larger gains at higher speeds support the benefit of mobility-induced bundle information. Among the evaluated budget-feasible mechanisms, the two bundle-based auctions achieve the highest revenues at truthful bids and under the tested strategic deviations.

\begin{table*}[t]
\centering
\caption{Strategic evaluation in the default market (500 test profiles, mean over seeds for learned auctions). Estimated regret is summed over the LSPs against truthful, randomly shaded, and strategic opponents. Revenue is evaluated at truthful bids, under unilateral and simultaneous approximate best-response deviations, and after three rounds of sequential deviations.}
\label{tab:strategic}
\renewcommand{\arraystretch}{1.05}
\footnotesize
\begin{tabular}{|l|c|c|c|c|c|c|c|}
\hline
 & \multicolumn{3}{c|}{\textbf{Regret against opponents that are}} & \multicolumn{4}{c|}{\textbf{Revenue}} \\
\cline{2-8}
\textbf{Mechanism} & \textbf{Truthful} & \textbf{Shaded} & \textbf{Strategic} & \textbf{Truthful} & \textbf{One deviates} & \textbf{All deviate} & \textbf{Three rounds} \\
\hline
HA-KVA & 0.26 & 0.43 & 0.30 & 4.61 & 4.46 & 4.12 & 4.01 \\
Handover-blind & 0.30 & 0.56 & 0.30 & 3.51 & 3.52 & 3.59 & 3.52 \\
Penalty ALM & 0.12 & 0.13 & 0.15 & 4.68 & 4.59 & 4.32 & 4.35 \\
Full bundle, no residual & 0.22 & 0.39 & 0.28 & 4.64 & 4.51 & 4.21 & 4.10 \\
SA per ES & 1.41 & 1.65 & 1.67 & 2.77 & 2.72 & 3.10 & 2.78 \\
VCG, clipped & 4.31 & 2.85 & 6.15 & 2.97 & 2.51 & 2.76 & 2.53 \\
HA-KVA, winner-contingent charge & 0.80 & -- & -- & 2.35 & -- & -- & -- \\
\hline
\end{tabular}
\end{table*}

Table~\ref{tab:strategic} further assesses strategic robustness. Against truthful opponents, HA-KVA has a 99th-percentile estimated regret of \msRgtTrPnnNineHA\ per profile, and on 300 of these profiles its mean regret ranges from \msAttRangeZero\ for seed 0 and from \msAttRangeFour\ for seed 4, the seed with the highest regret, across six attack configurations with up to 400 gradient steps and eight starts. The regret increases to \msRgtShHA\ and \msRgtStHA\ against shaded and strategic opponents, respectively, so HA-KVA is not DSIC. Under simultaneous approximate best-response deviations, HA-KVA loses \msAllDropHA\,\% of its truthful-bid revenue on the same profiles but still earns \msAllGainAdd\,\% more than the handover-blind auction, and after three rounds of sequential deviations its revenue decreases by \msIbrDropHA\,\%. These numbers characterize the tested deviations rather than equilibrium revenue. Computed from the lottery marginals, the probability of receiving no bundle, conditional on being charged, is \msNoBundleProb\,\% on average, which is the participation risk of lottery pricing. Applying winner-contingent payments without retraining yields a revenue of \msContRev\ and a regret of \msContRgt, which motivates a separate optimization of outcome-contingent payments.

Fig.~\ref{fig:sweeps}(a) sets the mean speed of all LSPs to one value. Every revenue falls with the speed, because more vehicles leave the segment before their next turn. Up to 10~m/s, where at most a few percent of the turns follow two handovers, the revenue gain of HA-KVA over the handover-blind auction ranges from \mcSpdRevGainAtFive\ to \mcSpdRevGainAtTen\,\%, including \mcSpdRevGainAtZero\,\% at 0~m/s, where Proposition~\ref{prop:val} makes every type additive. At 15, 20, and 30~m/s, the gain is \mcSpdRevGainAtFifteen, \mcSpdRevGainAtTwenty, and \mcSpdRevGainAtThirty\,\%, and at 30~m/s the estimated regret of the handover-blind auction, \mcSpdAddRgtThirty, nearly equals its revenue, \mcSpdAddRevThirty, whereas the estimated regret of HA-KVA stays at most \mcSpdRgtShareMax\,\% of its revenue across the sweep. In Fig.~\ref{fig:sweeps}(b), HA-KVA earns \mcBudRevGainMin\ to \mcBudRevGainMax\,\% more than the handover-blind auction at every budget and keeps \mcBudOracleShareMin\ to \mcBudOracleShareMax\,\% of the oracle bound, and with tight budgets the penalty ALM auction exceeds the budget in \mcBudPenBgvQuarter\,\% of the pairs.

The backhaul rate shapes the gain in the same way as the value of the rooms in Fig.~\ref{fig:model}. The revenue gain of HA-KVA over the handover-blind auction is \mcRbhRevGainAtOne\,\% at 1~Gb/s and \mcRbhRevGainAtTwo\,\% at 2~Gb/s, against \mcRbhRevGainAtQuarter\,\% at 0.25~Gb/s and \mcRbhRevGainAtTen\,\% at 10~Gb/s (Fig.~S3 of the supplementary material). In the market with 100-s think times, HA-KVA earns \mcThinkHA\ with an estimated regret of \mcThinkRgtShare\,\% of its revenue, while the estimated regret of the handover-blind auction, \mcThinkAddRgt, exceeds its revenue, \mcThinkAdd.

\begin{figure}[t]
\centering
\includegraphics[width=\columnwidth]{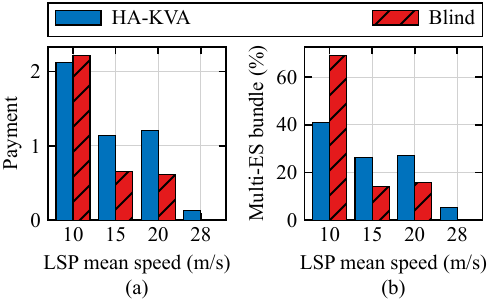}
\caption{(a) Mean payment and (b) probability of winning a bundle of two or more ESs per LSP in the default market, at truthful bids (mean over \mcNSeeds\ seeds).}
\label{fig:lsp}
\end{figure}
Fig.~\ref{fig:lsp} shows where the extra revenue of HA-KVA comes from, with the LSPs ordered by their mean speed. Under the handover-blind auction, the 10-m/s LSP, which bids the highest single-ES values, wins a bundle of two or more ESs with probability \mcLspMultiAddTen\,\%. HA-KVA lowers this probability to \mcLspMultiHATen\,\% and raises it for the 15-m/s and 20-m/s LSPs, whose bundles are worth more than their parts, to \mcLspMultiHAFifteen\ and \mcLspMultiHATwenty\,\% from \mcLspMultiAddFifteen\ and \mcLspMultiAddTwenty\,\%, and these two LSPs pay \mcLspPayHAFifteen\ and \mcLspPayHATwenty\ instead of \mcLspPayAddFifteen\ and \mcLspPayAddTwenty. The expected modeled value of the allocated bundles at truthful bids also rises, from \mcWelfareAdd\ to \mcWelfareHA.

\section{Conclusion}\label{sec:conclusion}
We studied the allocation and pricing of roadside KV-cache memory among competing LLM service providers in vehicular edge networks, with a valuation model that accounts for multiple handovers and yields superadditive valuations under separable session values. HA-KVA learns bundle allocation and payment rules that guarantee integral supply feasibility, budget feasibility, and individual rationality in expectation for truthful bidders, while reducing the empirical regret. In the default market, HA-KVA achieves \mcOracleShare\,\% of the full-information lottery revenue bound, which omits the incentive constraint, and improves the truthful-bid revenue over its singleton-bid counterpart by \mcGainAdd\,\%. Under simultaneous approximate best-response deviations, the improvement remains \msAllGainAdd\,\%. The truthful-bid revenue gain reaches \mcSpdRevGainAtTwenty\,\% at 20~m/s and \mcRbhRevGainAtTwo\,\% at a backhaul rate of 2~Gb/s. These results rest on an analytical TTFT model and synthetic session profiles, and they do not establish dominant-strategy truthfulness. Future work will investigate repeated auctions~\cite{10938918}, outcome-contingent payment optimization, contention-aware migration with joint backhaul scheduling, and validation with measured vehicular LLM workloads and serving latencies.

\bibliographystyle{IEEEtran}
\bibliography{refs}

\end{document}